\documentclass[10pt,letterpaper]{article}
\usepackage{grin-preprint}
\usepackage{amsmath,bm,booktabs,array,placeins}
\hypersetup{
 pdftitle={Inverse design of three-dimensional gradient-index beam shapers with neural ray congruences},
 pdfauthor={Roel Hacking, Lisa Kusch, Martijn Anthonissen, Wilbert IJzerman},
 pdfsubject={Nonparaxial inverse design of isotropic gradient-index optics},
 pdfkeywords={gradient-index optics, optimal transport, illumination design, freeform optics, neural networks}
}
\newcommand{\dd}{\mathrm{d}}
\newcommand{\nexterior}{n_e}
\newcommand{\nb}{n_b}
\newcounter{example}
\renewcommand{\theexample}{\Alph{example}}
\newcommand{\exampleheading}[2]{\par\addvspace{1ex}\noindent\refstepcounter{example}\label{ex:#1}\textbf{Example \theexample: #2.}\enspace}
\newcommand{\exampleref}[1]{\hyperref[ex:#1]{Example~\ref*{ex:#1}}}
\begin{document}
\title{Inverse design of three-dimensional gradient-index beam shapers with neural ray congruences}
\author{Roel Hacking,\authormark{1,*} Lisa Kusch,\authormark{1}
Martijn Anthonissen,\authormark{1} and Wilbert IJzerman\authormark{1,2}}
\address{\authormark{1}Eindhoven University of Technology, PO Box 513,
5600 MB Eindhoven, The Netherlands\\
\authormark{2}Signify, High Tech Campus 7, 5656 AE Eindhoven, The Netherlands}
\email{\authormark{*}r.g.j.hacking@tue.nl}

\begin{abstract}
A gradient-index (GRIN) lens bends rays inside the material, which allows even a flat-faced lens to transform some light source into a prescribed irradiance pattern. We present a method for the design of such lenses with an index that varies in three dimensions. For collimated or point-source illumination, we first use optimal transport to assign a target point to each ray. These endpoints are joined by curves, which are fitted simultaneously with an optical path length until they are normal to the wavefronts (the level surfaces of the path length). The index is then the magnitude of the path-length gradient. We use neural networks to correct the initial curves and the path length to satisfy this so-called normality condition, as well as to minimize the required refractive index contrast. Unlike differentiable ray tracing methods, this method requires no ray tracing during optimization. A 10\,mm slab is designed in about 4--19\,s on a single GPU. Across five initializations, independent ray tracing gives estimated image errors below 0.11\% on one screen, and below 0.41\% if one lens is used to produce different images on two screens. For an example with an extended source that has an RMS angular spread of 24.5\,mrad, we refine the zero-\'{e}tendue design using differentiable ray tracing, and obtain an image error of about 2.8\%. We also consider the design of GRIN lenses with freeform faces. For an assumed index range, our best GRIN design in this case (for a particular source and target) is 8.1\% shorter than the best homogeneous double-freeform design we found, and 32.1\% shorter if the face tilts of both designs are limited to $20^\circ$.
\end{abstract}

\section{Introduction}
An illumination lens redistributes an incident beam into a prescribed irradiance pattern, i.e., a distribution of power per unit area. A homogeneous lens does this by refraction at the surfaces, while a gradient-index (GRIN) lens also bends the rays inside the material. As a result, a GRIN lens can work even with flat entrance and exit faces. Combined with curved faces, this freedom can also be used to shorten a lens.

A few studies have already considered the GRIN lens design problem in the context of beam shaping. For example, Kunkel and Leger design such GRIN lenses by prescribing how the beam should evolve inside the medium. To this end, they interpolate a ray mapping between the input and output planes along the axis, and then recover the index from this evolution. In two dimensions, this is done using the wavefronts normal to the prescribed rays \cite{Kunkel2017}, whereas in three dimensions they use phase retrieval with paraxial beam propagation \cite{Kunkel2020}. Lippman and Schmidt \cite{Lippman2020} instead use a piecewise-continuous index profile with two planar surfaces to produce a prescribed far-field irradiance from a point source.
Other approaches optimize an index volume for wave-optical mode conversion \cite{Barre2022}, or make use of the coordinate map of transformation optics \cite{Liu2013}.
These existing methods, however, are either restricted to two dimensions, rely on a paraxial approximation, or only vary the refractive index in the transverse direction.

In freeform illumination optics, the design usually starts from an optical mapping that assigns a target point to each source point while conserving energy \cite{Feng2016}. That is, we want some mapping that correctly transforms the light source into the desired target distribution. Such a mapping presumes that a single ray passes through each source point, as is the case for a collimated beam or a point source. However, energy conservation alone does not fix such a mapping. It is further restricted by reflection or refraction at the freeform surfaces. These conditions are commonly formulated as an optimal transport problem with a cost function that depends on the optical system. For example, a lens with two freeform surfaces leads to the cost that Rubinstein and Wolansky \cite{Rubinstein2007} and Yadav et al.\ \cite{Yadav2019} derived from the equal optical path length of all rays. B\"osel and Gross \cite{Bosel2018} designed two freeform surfaces that prescribe the outgoing wavefront together with the irradiance, and we previously computed such mappings using a neural network \cite{Hacking2025}.

For a freeform lens, the two surfaces can be computed directly from the optical mapping, without ray tracing. Methods of this type are known as inverse methods. In a GRIN lens, however, the index field $n(\mathbf r)$ that produces the required ray paths is not given by the mapping directly, and must be determined separately. In forward methods, such an index field is found by iterative ray tracing. For example, Teh et al.\ \cite{Teh2022} traced rays through an index field defined on a grid, and used an adjoint method to compute the gradient of the outcome with respect to the index values on the grid. However, if the target is an irradiance, the image must be estimated from many traced rays in every iteration, and this estimate is noisy.

In this paper, we present a neural network-based inverse method for GRIN lenses. The method is based on a classical property of isotropic media \cite{BornWolf1999}: rays that are perpendicular to one wavefront remain perpendicular to all later wavefronts, and form a so-called \emph{normal ray congruence}. Conversely, if a family of curves is normal to the level surfaces of some function $V$, then these curves are rays of the index $n=|\nabla V|$, and $V$ is their optical path length \cite{Borghero2016}. In a plane, such a function exists for every family of non-crossing curves. This was used by Kunkel and Leger \cite{Kunkel2017} and by Gashi et al.\ \cite{Gashi2026} to derive the index from prescribed rays. However, in three dimensions such a function only exists if the unit tangents $\hat{\mathbf s}$ of the curves satisfy $\hat{\mathbf s}\cdot(\nabla\times\hat{\mathbf s})=0$, which prescribed curves generally do not. We therefore determine the curves and the function $V$ simultaneously. We first draw curves between the endpoints prescribed by the optical mapping (which is based on optimal transport), and then adjust these curves and $V$ until each curve is tangent to $\nabla V$. We will refer to this condition as normality. The adjustments are represented by two small neural networks. Their outputs are multiplied by factors that vanish at the lens faces, so that Snell's law is satisfied at both faces, regardless of the values of the network parameters. An advantage of this approach is that normality is a condition on derivatives at a point. It thus requires no rays to be traced during the optimization, as would be required for differentiable ray tracing methods. Ray tracing is used only afterwards, to evaluate the lens.

Our contributions are as follows. First, we use this approach to construct three-dimensional GRIN slabs for a prescribed target irradiance, for either collimated or point-source illumination (Section~\ref{sec:single}). Second, we extend this construction to two target screens. In this case, we first compute an outgoing wavefront compatible with both target irradiances (Section~\ref{sec:two}).
Third, we use the resulting lens as the starting point for an extended source, and refine it using differentiable ray tracing (Section~\ref{sec:extended}).
Finally, we combine the zero-\'{e}tendue construction with freeform faces, replacing the flat faces of the other examples. For one example and for a particular assumed index range, this results in lenses that are shorter than the best homogeneous double-freeform lenses we found (Section~\ref{sec:compact}).

\section{GRIN slab for one target screen}
\label{sec:single}
\subsection{Problem and notation}
\begin{figure}[htbp]
 \centering
 \includegraphics{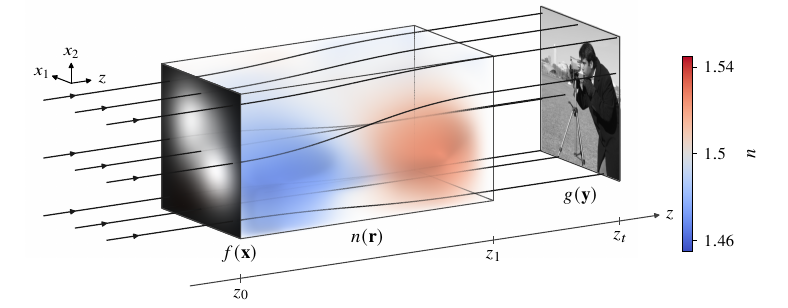}
 \caption{Design problem for a single screen. A collimated beam with entrance irradiance $f$ enters a GRIN lens with flat faces. The beam should leave the lens with irradiance $g$, and should still be collimated along the optical axis.}
 \label{fig:problem}
\end{figure}

We wish to find the index field of a lens that turns an incident beam into a prescribed irradiance on a screen (see Fig.~\ref{fig:problem}\ and the list of symbols in Table~\ref{tab:symbols}). We write $\mathbf{r}=(\mathbf{x},z)$, where $\mathbf{x}=(x_1,x_2)$ is the transverse position and $z$ the optical axis. The lens occupies the region $z_0\leq z\leq z_1$, and thus has thickness $L=z_1-z_0$. It is illuminated over the source domain $\mathcal S$ on the entrance face. The exterior has a constant index $\nexterior$, while the isotropic index $n(\mathbf{r})>0$ inside the lens is what we wish to find. The entrance irradiance on $\mathcal S$ is denoted by $f(\mathbf x)$, and the target irradiance $g(\mathbf y)$ is prescribed on the target domain $\mathcal T$ of a screen at $z=z_t>z_1$. Both are divided by the incident power, such that $\int_{\mathcal S} f(\mathbf{x})\,\dd\mathbf{x} =\int_{\mathcal T} g(\mathbf y)\,\dd\mathbf y=1$. In all examples, we use $\mathcal S=\mathcal T=[-a,a]^2$, though the method does not inherently require this. Additionally, for this initial case, we require the output to be collimated along the positive $z$-direction, so that the pattern does not depend on the screen distance. Lengths are in millimeters, although a uniformly scaled design has the same rays under geometrical optics.

\begin{table}[tbp]
\caption{Main notation.}
\label{tab:symbols}
\centering\small
\renewcommand{\arraystretch}{1.08}
\setlength{\tabcolsep}{4pt}
\begin{tabular}{@{}p{0.30\linewidth}p{0.66\linewidth}@{}}
\toprule
Symbol & Meaning\\
\midrule
\multicolumn{2}{@{}l}{\textit{Geometry and transport}}\\
$\mathbf r=(\mathbf x,z)$ & Position; transverse part $\mathbf x=(x_1,x_2)$.\\
$\mathcal S$, $\mathcal T$ (or $\mathcal T_1,\mathcal T_2$) & Source and target domains.\\
$z_0,z_1,z_t$, $L=z_1-z_0$ & Face and screen positions; slab thickness.\\
$f$, $g$ (or $g_1,g_2$) & Normalized entrance and target irradiances.\\
$\mathbf y$ (or $\mathbf y_2$) & Target position, used as the ray label.\\
$\mathbf m$, $\mathbf h=\mathbf m^{-1}$, $\psi$ & Optical mapping and its inverse, $\mathbf h=\mathbf y+\nabla\psi$.\\
$\mathbf h_2$ & Mapping from the second screen to the first.\\
\addlinespace[3pt]
\multicolumn{2}{@{}l}{\textit{Index and ray congruence}}\\
$n$, $\nexterior$, $\nb$ & Interior, exterior and reference material indices.\\
$V_s$, $V$, $V_t$ & Incident, interior, outgoing path lengths.\\
$\mathbf p$, $p_z$ & Optical momentum, $\nabla_{\mathbf r}V=(\mathbf p,p_z)$.\\
$\boldsymbol\eta=(\mathbf y,u)$, $\mathbf J$ & Ray coordinates (depth $u$); Jacobian $\partial\mathbf r/\partial\boldsymbol\eta$.\\
$\mathbf x_{\mathrm H}$, $V_{\mathrm H}$ & Interpolants imposing the face conditions.\\
$\mathbf v$, $v_V$ & Network corrections to curves and path length.\\
$\mathcal L_N$, $\mathcal L_C$ & Normality mismatch and contrast penalty.\\
\addlinespace[3pt]
\multicolumn{2}{@{}l}{\textit{Extended sources and accuracy}}\\
$\mathcal F(\mathbf x,\mathbf p)$ & Incident power distribution over position and momentum.\\
$\lambda$, $\sigma_{\mathrm{out}}$ & Angular-penalty weight and RMS output slope.\\
$\mathbf g_{\mathrm{ray}}$, $\mathbf g$ & Traced and prescribed power per pixel.\\
$\varepsilon_I$, $\varepsilon_{\mathrm{OT}}$ & Image error and transport error.\\
\bottomrule
\end{tabular}
\end{table}

\begin{figure}[htbp]
 \centering
 \includegraphics{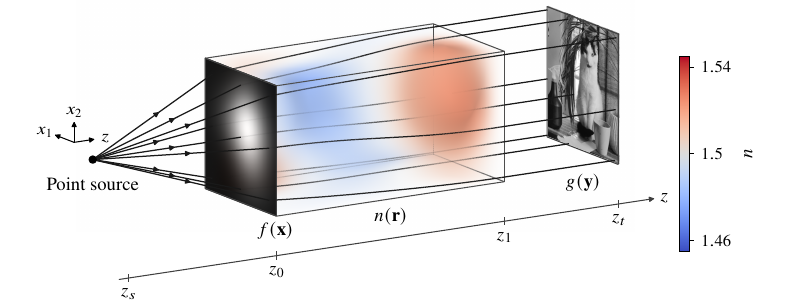}
 \caption{The same design problem for a point source. A point source at a finite distance provides a single incident direction at each entrance point, and the \'{e}tendue is therefore still zero. The drawing shows \exampleref{point-cat}.}
 \label{fig:setup-point}
\end{figure}

The optical path length $V(\mathbf r)$ is defined as the integral of the index along a ray, measured from a reference wavefront. The level surfaces of $V$ are the wavefronts, while the gradient of $V$ points along the rays and has magnitude $n$. The latter is known as the eikonal equation, i.e., $|\nabla_{\mathbf r}V|=n$. The gradient $\nabla_{\mathbf r}V$ is also referred to as the optical momentum of the ray. We denote its two transverse components by $\mathbf p$ and the axial component by $p_z$, such that $\nabla_{\mathbf r}V=(\mathbf p,p_z)$. The incident beam can be described in the same way by an optical path length $V_s(\mathbf{x})$ on the entrance plane, where the incident rays have the transverse momentum $\mathbf p_s=\nabla V_s$. For input collimated along the $z$-axis, $V_s$ is constant. For a point source at $(\mathbf x_s,z_s)$ in the exterior (see Fig.~\ref{fig:setup-point}), we have
\begin{equation}
 V_s(\mathbf{x})=\nexterior\sqrt{(z_0-z_s)^2+|\mathbf{x}-\mathbf x_s|^2},
 \qquad z_s<z_0.
 \label{eq:point}
\end{equation}
The incident directions and the entrance irradiance are prescribed separately. That is, we assume that the point source emits with the angular distribution that results in the chosen $f$.

We only consider rays that travel forward, i.e., $p_z>0$. As such, each ray crosses every plane of constant $z$ exactly once, and is described by its position $\mathbf x(z)$ and momentum $\mathbf p(z)$. The ray equations are then given by
\begin{equation}
 \frac{\dd\mathbf{x}}{\dd z}=\frac{\mathbf{p}}{p_z},\qquad
 \frac{\dd\mathbf{p}}{\dd z}=\frac{n\nabla_{\mathbf x} n}{p_z},\qquad
 p_z=\sqrt{n^2-|\mathbf{p}|^2}.
 \label{eq:ray}
\end{equation}
At a flat face, the position and transverse momentum are continuous. As $|\mathbf p|=n\sin\theta$ for a ray at angle $\theta$ to the axis, the latter is Snell's law. The index just inside each face is part of the design. In all examples, $z_0=0$ and the lens is in air ($\nexterior=1$).

\subsection{Flux redistribution by optimal transport}
\label{sec:transport}
Since the output is collimated, each ray leaves the lens at the transverse position $\mathbf y$ where it reaches the screen. Let $\mathbf m:\mathcal S\to\mathcal T$ be the optical mapping that takes the entrance point $\mathbf x$ of a ray to the target point $\mathbf y=\mathbf m(\mathbf x)$. As we will label the rays by $\mathbf y$, we work with the inverse mapping $\mathbf h=\mathbf m^{-1}$, which we write as
\begin{equation}
 \mathbf h(\mathbf y)=\mathbf y+\nabla\psi(\mathbf y),\qquad
 g(\mathbf y)=f(\mathbf h(\mathbf y))\det(\mathbf{I}+D^2\psi(\mathbf y)).
 \label{eq:ot}
\end{equation}
In this equation, $\mathbf I$ is the identity matrix and $D^2\psi$ is the Hessian of the potential $\psi$. The second relation expresses energy conservation. That is, the power $g\,\dd\mathbf y$ on a target area $\dd\mathbf y$ enters the lens through the area $\det(\mathbf I+D^2\psi)\,\dd\mathbf y$ around $\mathbf h(\mathbf y)$, where the irradiance is $f$. This relation is a Monge--Amp\`ere equation for $\psi$. We solve it together with the transport boundary condition $\mathbf h(\partial\mathcal T)=\partial\mathcal S$, i.e., the boundary of the target domain is mapped to that of the source domain. The equation determines $\psi$ up to a constant, which we fix by a zero mean. Finally, requiring $\mathbf{I}+D^2\psi$ to be positive definite selects the quadratic-cost optimal transport map \cite{Brenier1991}. We use this cost as the resulting mapping is the gradient of a scalar function, which allows a closed-form starting estimate of the optical path length in Section~\ref{sec:curves}.

Equation~\eqref{eq:ot} is solved on successively finer grids using the fixed-point iteration of Benamou, Froese and Oberman \cite{Benamou2010}, where each step requires solving a Poisson equation. We represent $\psi$ by a quintic spline, as the index and its gradient involve derivatives of $\psi$ up to third order. For all examples, we use images as the targets. Since target images only prescribe the power on each pixel, we take $g$ to be a smooth, positive function whose integral over each pixel equals that power.

\subsection{Ray curves satisfying the interface conditions}
\label{sec:curves}
\begin{figure}[tbp]
 \centering
 \includegraphics{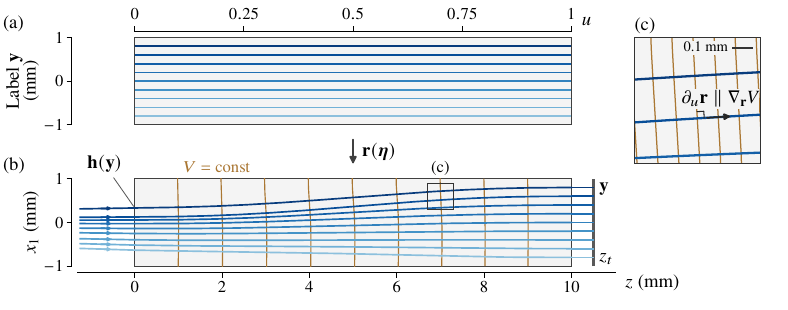}
 \caption{Ray coordinates of the fitted lens of \exampleref{point-cat} (Section~\ref{sec:examples}). (a) In ray coordinates $\boldsymbol\eta=(\mathbf y,u)$, each curve is a line of constant label $\mathbf y$. The labels shown lie on the line $x_2=0$ of the target, and are colored as their curves in (b) and (c). (b) The map $\mathbf r(\boldsymbol\eta)$ takes these lines to the fitted curves, which run from $\mathbf h(\mathbf y)$ on the entrance face to $\mathbf y$ on the exit face and the screen at $z_t$, projected onto the $x_1$--$z$ plane. Example wavefronts are drawn in gold at equal steps of the optical path length $V$. (c) The boxed region of (b), magnified, with finer wavefront steps.\ Normality requires each curve to meet the wavefronts at right angles, i.e., the tangent $\partial_u\mathbf r$ to be parallel to $\nabla_{\mathbf r}V$.}
 \label{fig:raycoords}
\end{figure}

We will construct curves that connect the endpoints prescribed by the mapping, together with an optical path length, such that the interface conditions at both faces are satisfied. Both contain free parameters, which are fitted in Section~\ref{sec:fit} such that the curves become normal to the wavefronts, while the index contrast is kept small. Each curve is labeled by its target point $\mathbf y$ and parametrized by the normalized depth $u\in[0,1]$. Using the ray coordinates $\boldsymbol\eta=(\mathbf y,u)$, we can write these curves as
\begin{equation}
 \mathbf{r}(\boldsymbol\eta)=(\mathbf x(\boldsymbol\eta),z_0+Lu),\qquad
 \mathbf x(\mathbf y,0)=\mathbf h(\mathbf y),\qquad
 \mathbf x(\mathbf y,1)=\mathbf y.
 \label{eq:chart}
\end{equation}
Surfaces of constant $u$ are thus planes of constant $z$, and $\partial_u z=L$. We denote the optical path length in ray coordinates by $\tilde V(\boldsymbol\eta)=V(\mathbf r(\boldsymbol\eta))$, and the Jacobian matrix by $\mathbf J=\partial\mathbf r/\partial\boldsymbol\eta$. The curves must not cross, and $\mathbf J$ must be invertible, such that each point of the lens has unique ray coordinates (see Fig.~\ref{fig:raycoords}).

At both faces, the curves must connect to the exterior beam. We number the entrance and exit faces by $j=0$ and $j=1$, such that face $j$ lies at $u=j$. As the transverse momentum is continuous across a flat face, the value $\mathbf p_j$ just inside face $j$ must equal that of the exterior beam. That is, $\mathbf p_0=\mathbf p_s(\mathbf h(\mathbf y))$ at the entrance and $\mathbf p_1=\mathbf 0$ at the exit, where the output is collimated. Given the face index $n_j$, the axial momentum is then $p_{z,j}=\sqrt{n_j^2-|\mathbf p_j|^2}$. At face $j$, a curve is tangent to $\nabla_{\mathbf r}V=(\mathbf p_j,p_{z,j})$ if its tangent $\partial_u\mathbf r=(\partial_u\mathbf x,L)$ is parallel to this vector, i.e., if $\partial_u\mathbf r=(L/p_{z,j})\nabla_{\mathbf r}V$. Additionally, by the chain rule, the path length changes along the curve at the rate $\partial_u\tilde V=\nabla_{\mathbf r}V\cdot\partial_u\mathbf r$. Using $|\nabla_{\mathbf r}V|=n_j$, we can combine these two relations to obtain
\begin{equation}
 \partial_u\mathbf x=L\frac{\mathbf p_j}{p_{z,j}},\qquad
 \partial_u\tilde V=L\frac{n_j^2}{p_{z,j}}\qquad\text{at }u=j.
 \label{eq:faceconditions}
\end{equation}
The optical path length is continuous across a face as well. As such, the exterior beams also prescribe $\tilde V$ on the faces, namely $V_s(\mathbf h(\mathbf y))$ at the entrance and a constant at the exit, where the outgoing wavefronts are planes (when we require a collimated output). This constant is not prescribed by the design problem, and sets the optical path length of the rays through the lens, and thereby the mean index. We let it exceed the smallest entrance value by $\nb L$, which is the optical path length of a straight path through material of the reference index $\nb$.

We impose these conditions using quintic Hermite interpolants $\mathbf x_{\mathrm H}$ and $V_{\mathrm H}$. These are quintic polynomials in $u$ that take the face values of Eq.~\eqref{eq:chart} and of $\tilde V$, the slopes of Eq.~\eqref{eq:faceconditions}, and zero second derivatives at both faces. For collimated input, the slopes $\partial_u\mathbf x$ vanish at the faces. In this case, we obtain $\mathbf x_{\mathrm H}=\mathbf h+s_0(u)(\mathbf y-\mathbf h)$, where $s_0(u)=10u^3-15u^4+6u^5$ is the quintic polynomial that increases from 0 to 1 with vanishing first and second derivatives at both ends.\ Kunkel and Leger \cite{Kunkel2020} use the cubic $3u^2-2u^3$ in the same way, though we will need the zero curvature of the quintic at the faces below.\ The profile $s_0$ sets where along the depth the rays bend, which affects the required index contrast. As it is not clear which profile is best, we let the fit adjust it by adding
\begin{equation}
 \delta s(u)=64u^3(1-u)^3\sum_{k=0}^{K-1} c_k P_k(2u-1),
 \label{eq:depthprofile}
\end{equation}
where $P_k$ are Legendre polynomials, and the $K$ coefficients $c_k$ are shared by all rays. We write $s=s_0+\delta s$. The factor $u^3(1-u)^3$ ensures that the curves $\mathbf x_{\mathrm H}+\delta s(u)(\mathbf y-\mathbf h)$ keep their face values and slopes.

In general, these curves will not be normal to the wavefronts of $V_{\mathrm H}$. For collimated input, however, we can derive in closed form a term that makes them nearly normal. The curves $\mathbf h+s(\mathbf y-\mathbf h)=\mathbf y+(1-s)\nabla\psi$ have the slope $\partial_u\mathbf x=-s'(u)\nabla\psi$ and the transverse Jacobian matrix $\mathbf A=\partial\mathbf x/\partial\mathbf y =\mathbf I+(1-s)D^2\psi$. This matrix is symmetric, as $\mathbf h$ is the gradient of a scalar function. Since $z$ does not depend on $\mathbf y$, the chain rule gives $\nabla_{\mathbf y}\tilde V=\mathbf A^{\top}\mathbf p$, while normality requires $\mathbf p=p_z\,\partial_u\mathbf x/L$. If the displacements $|\mathbf y-\mathbf h|=|\nabla\psi|$ of the rays are small compared with the thickness $L$, we have $p_z=\nb$ to leading order. Using the symmetry of $\mathbf A$, we then find $\nabla_{\mathbf y}\tilde V=-(\nb/L)s'(u)\mathbf A\nabla\psi$, which is the gradient with respect to $\mathbf y$ of
\begin{equation}
 V_{\mathrm{lead}}=-\frac{\nb}{L}s'(u)
 \left[\psi+\frac{1-s(u)}2|\nabla\psi|^2\right],
 \label{eq:leading}
\end{equation}
where $\psi$ and its gradient are evaluated at $\mathbf y$. As $s'$ and $s''$ vanish at the faces, Eq.~\eqref{eq:faceconditions} still holds. For a thick slab, the curves are thus nearly normal to the wavefronts of $V_{\mathrm H}+V_{\mathrm{lead}}$. As this holds for any coefficients $c_k$, the fit can adjust the profile without losing this property. We also use the same $V_{\mathrm{lead}}$ for point-source illumination, though it is only approximate there.

Finally, the remaining corrections are supplied by two neural networks. Adding their outputs $\mathbf v$ and $v_V$ to these starting forms gives
\begin{align}
 \mathbf x&=\mathbf x_{\mathrm H}+\delta s(u)[\mathbf y-\mathbf h(\mathbf y)]
                  +w(u)\mathbf v(\boldsymbol\phi),\label{eq:networkx}\\
 \tilde V&=V_{\mathrm H}+V_{\mathrm{lead}}+\nb L\,w(u)v_V(\boldsymbol\phi).\label{eq:networks}
\end{align}
The unknowns are the network parameters and the coefficients $c_k$, which we fit separately for each source and target. Both networks take the inputs $\boldsymbol\phi=(\mathbf y/a,(\mathbf y-\mathbf h)/a,\psi/a^2,2u-1)$, which are determined by $\boldsymbol\eta$ and the mapping. As the factor $w(u)=16u^2(1-u)^2$ vanishes at both faces together with its first derivative, the face values and slopes hold for all parameter values. The face indices are fitted as well. They are given by $n_j=\nb(1+v_V)$, where the network is evaluated at $u=j$, and enter the interpolants through Eq.~\eqref{eq:faceconditions}.

\subsection{Aligning the curves with the wavefronts}
\label{sec:fit}
We can use the Jacobian matrix to convert the gradient of the path length from ray coordinates to physical coordinates. The momentum and the index at $\mathbf{r}(\boldsymbol\eta)$ are then given by
\begin{equation}
 (\mathbf p,p_z)=\nabla_{\mathbf r}V
 =\mathbf{J}^{-\top}\nabla_{\boldsymbol\eta}\tilde V(\boldsymbol\eta),\qquad
 n=|\nabla_{\mathbf r}V|.
 \label{eq:realization}
\end{equation}
As the index is defined in this way, the eikonal equation holds wherever $\mathbf J$ is invertible. It thus only remains to make the curves follow $\nabla_{\mathbf r}V$. To this end, we compare the slope of the curve with the slope $\mathbf p/p_z$ of a ray with this momentum at $M$ sample points $\boldsymbol\eta_i$ (see Fig.~\ref{fig:raycoords}(c)). The normality loss is the mean squared difference between the two, i.e.,
\begin{equation}
 \mathcal L_N=\frac1M\sum_{i=1}^M
 \left|\frac{\partial_u\mathbf x(\boldsymbol\eta_i)}{\partial_u z(\boldsymbol\eta_i)}
 -\frac{\mathbf p(\boldsymbol\eta_i)}{p_z(\boldsymbol\eta_i)}\right|^2.
 \label{eq:normality}
\end{equation}
If the two slopes agree everywhere and the curves do not cross, the curves will obey the ray equations~\eqref{eq:ray}.

However, normality alone does not prevent neighboring curves from crossing, which happens where the determinant of $\partial\mathbf x/\partial\mathbf y$ reaches zero. We therefore penalize determinants below a small threshold $d_0$. Additionally, normality only fixes the directions of the rays, and not the spacing of the wavefronts, which leaves freedom in the index. We use this freedom to limit the index contrast with a weak penalty $\mathcal L_C$. Writing $\langle\cdot\rangle$ for the sample mean, $[t]_+=\max(t,0)$ and $\ell=\log(n/\nb)$, we minimize
\begin{align}
 \mathcal L&=\mathcal L_N
 +\mu_D\left\langle[d_0-\det(\partial\mathbf x/\partial\mathbf y)]_+^2\right\rangle
 +\mu_C\mathcal L_C,\label{eq:idealloss}\\
 \mathcal L_C&=4\left[\beta^{-1}\log\langle\cosh(\beta\ell)\rangle\right]^2,
 \label{eq:envelope}
\end{align}
where $\mu_D$ and $\mu_C$ are weights, and $\beta>0$ is a constant. The bracket in Eq.~\eqref{eq:envelope} is a smooth version of the largest $|\ell|$ among the samples, which it approaches for large $\beta$. As such, $\mathcal L_C$ penalizes the largest relative departure of the index from $\nb$. The weight $\mu_C$ is small, so that $\mathcal L_C$ only selects among nearly normal solutions. For collimated input and output at flat faces, multiplying the index by a uniform factor leaves the rays unchanged. In this case, the level of the index is arbitrary.
We therefore replace $\mathcal L_C$ by its minimum over this factor, which is given by
\begin{equation}
 \mathcal L_C=\left[
 \beta^{-1}\log\langle e^{\beta\ell}\rangle
 +\beta^{-1}\log\langle e^{-\beta\ell}\rangle\right]^2.
 \label{eq:freecontrast}
\end{equation}
For large $\beta$, the two terms of this expression approach $\max\ell$ and $-\min\ell$, whose sum is $\log(n_{\max}/n_{\min})$. Equation~\eqref{eq:freecontrast} is therefore a smooth version of the squared logarithm of the index contrast $n_{\max}/n_{\min}$. In all other geometries, we use Eq.~\eqref{eq:envelope} as it stands.
Finally, if the index must stay within an interval $[n_{\mathrm{lo}},n_{\mathrm{hi}}]$, we add
\begin{equation}
 \mu_R\left\langle[n_{\mathrm{lo}}-n]_+^2
                    +[n-n_{\mathrm{hi}}]_+^2\right\rangle
 \label{eq:windowloss}
\end{equation}
to the loss, where $n_{\mathrm{lo}}$ and $n_{\mathrm{hi}}$ are the required bounds moved inward by a margin $\delta_n$.

We minimize the loss using the self-scaled Broyden method of Urb\'an et al.\ \cite{Urban2025}, with all necessary derivatives computed by automatic differentiation. After the fit, the contrast can be lowered further without changing the rays. Replacing $V$ by $\Phi(V)$ for an increasing function $\Phi$ keeps the wavefronts and the rays, while the index is multiplied by the factor $\Phi'(V)$, which is constant on each wavefront but can differ between them. We take $\Phi'=1+\chi(\tau)(b_0+b_1\tau)$, where $\tau=(V-V_a)/(V_b-V_a)$ is held within $[0,1]$, and runs from the last wavefront that touches the entrance face, $V=V_a$, to the first that touches the exit face, $V=V_b$. The factor $\chi$ is a product of at most two terms, namely $\tau^2$ if the rays cross the entrance face obliquely and $(1-\tau)^2$ if they cross the exit face obliquely. For normal incidence at both faces, we have $\chi=1$. As a result, $\Phi'=1$ on the wavefronts that touch an obliquely crossed face, where the transverse momentum $\Phi'\mathbf p$ must keep its exterior value. At normal incidence, on the other hand, $\mathbf p=\mathbf 0$ and only the face index changes. We then use a linear program over dense samples of the field to choose $b_0$ and $b_1$, such that the largest index is minimized without lowering the smallest.
For collimated input and output at flat faces, a uniform factor is allowed as well, which we use to place the index inside a requested range.

\subsection{Evaluation by ray tracing}
\label{sec:evaluation}
In order to evaluate each design, we trace rays through the fitted index using Eq.~\eqref{eq:ray}, including refraction at both faces. As the fit is not exactly normal, these rays will deviate somewhat from the fitted curves. At each point of a ray, we first need to find its ray coordinates, which is done using Newton's method. We can then obtain $n$ and its gradient from Eq.~\eqref{eq:realization}. The rays are integrated using a fourth-order Runge--Kutta method, and convergence is checked by doubling the number of steps. Additionally, we sample the field densely to verify that the determinant of Eq.~\eqref{eq:idealloss} and $p_z$ stay positive, and search for the index extrema to check prescribed index bounds. As traced rays near the beam edge may stray outside the fitted curves, we extended the ray coordinates to 2\% beyond $\mathcal T$, and included this margin in these two checks. The index ranges we report refer to the illuminated region.

We define the landing error of a ray as the distance between the point where it reaches the screen and the target point assigned to it by the mapping. For all initializations, we traced the same 8192 rays, drawn independently of the fitting samples and in proportion to the incident power. Based on these rays, we report the RMS and the 99th percentile (p99) of the landing error (see Table~\ref{tab:examples}).

We also wish to estimate the irradiance itself. To this end, we trace the rays that the mapping assigns to the four corners of each target pixel. Together, these four rays bound the tube of rays that should carry the power of that pixel. As they land slightly displaced from the corners, part of this power ends up on neighboring pixels.
Specifically, if the corner rays land displaced by $\boldsymbol\delta$ from their corners, the power crossing a pixel edge with unit normal $\hat{\mathbf n}$ is given by $\int\rho\,\boldsymbol\delta\cdot\hat{\mathbf n}\,\dd s$ along the edge, where $\rho$ is the irradiance delivered by the mapping. We evaluate this integral from the values at the two corners of the edge. To first order in $\boldsymbol\delta$, the traced power on a pixel is then the power delivered by the mapping minus the net power leaving through its four edges.
The advantage of this ray-tube estimate is that it has no sampling noise, though it assumes that the displacements are small compared with the irradiance features. Each corner ray is retraced with twice as many steps, until the estimated integration error is below 0.01 pixel widths.

Let $g_k$ and $g_{\mathrm{ray},k}$ be the prescribed and the traced power on pixel $k$, both divided by the incident power, such that $\sum_k g_k=1$. Power missing the target counts as error. Using $\mathbf g=(g_k)$ and $\mathbf g_{\mathrm{ray}}=(g_{\mathrm{ray},k})$, we define the image error as
\begin{equation}
 \varepsilon_I=\frac{\|\mathbf g_{\mathrm{ray}}-\mathbf{g}\|_2}{\|\mathbf{g}\|_2}.
 \label{eq:imageerror}
\end{equation}
The transport error $\varepsilon_{\mathrm{OT}}$ is the same quantity, but with $\mathbf g_{\mathrm{ray}}$ replaced by the power the mapping delivers to each pixel\ (for two screens, this includes the outgoing wavefront of Section~\ref{sec:two}).

\subsection{Single-screen examples}
\label{sec:examples}

We consider two examples. Both use a $2\times2\,\mathrm{mm}^2$ aperture ($a=1$\,mm), a 10\,mm slab with $\nb=1.5$. The screen is positioned at $z_t=10.5$\,mm, and both target images have a resolution of $256\times 256$ pixels. For the entrance irradiances, we use mixtures of three Gaussians. To keep the determinant $g/f(\mathbf h)$ in Eq.~\eqref{eq:ot} bounded where a density is close to zero, we add a uniform background to each density before normalizing (5\% of the mean for the images and 0.1\% for the Gaussian mixtures), which is included in the figures.

For the depth ray profile of Eq.~\eqref{eq:depthprofile}, we used $K=8$ coefficients, and in the loss $d_0=0.008$, $\mu_D=4$, $\mu_C=10^{-7}$ and $\beta=1024$. These constants were set by hand, and are the same in all examples. Each network has two hidden layers of width 32 with tanh activation functions, and thus 2667 fitted parameters in total. We ran the fit for 2800 iterations using $M=8192$ quasi-random (scrambled Sobol) sample points. As the result depends on the random initialization of the network parameters, we repeated every fit five times and report the range, while the figures and tables show the first of these. All computations were performed on a single NVIDIA RTX~4090 GPU.

\exampleheading{collimated-cameraman}{collimated input and cameraman target}
In the first example, the input beam is collimated, and the target is the cameraman image that is distributed with scikit-image \cite{VanDerWalt2014}.

\exampleheading{point-cat}{point input and cat target}
In the second example, a point source at $(0,0,-20)$\,mm illuminates the entrance face with a different mixture, and the target is a photograph of a cat.

\begin{figure}[tbp]
 \centering
 \includegraphics{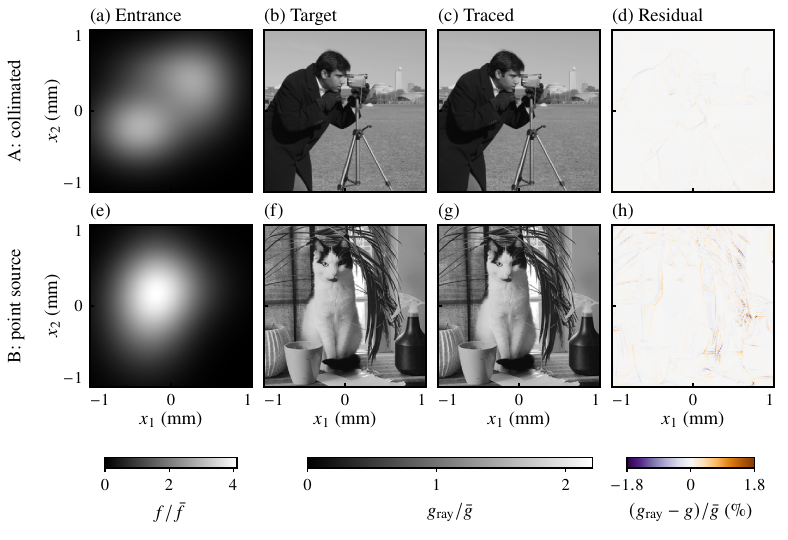}
 \caption{Single-screen results for (a--d) \exampleref{collimated-cameraman} and (e--h) \exampleref{point-cat}. From left to right, the panels show the entrance irradiance, target, traced image and residual. In the color scales, $\bar f$ denotes the mean entrance irradiance and $\bar g$ the mean power per pixel.\ The largest residual magnitudes are 0.788\% (A) and 1.764\% (B).}
 \label{fig:single}
\end{figure}
\begin{figure}[tbp]
 \centering
 \includegraphics{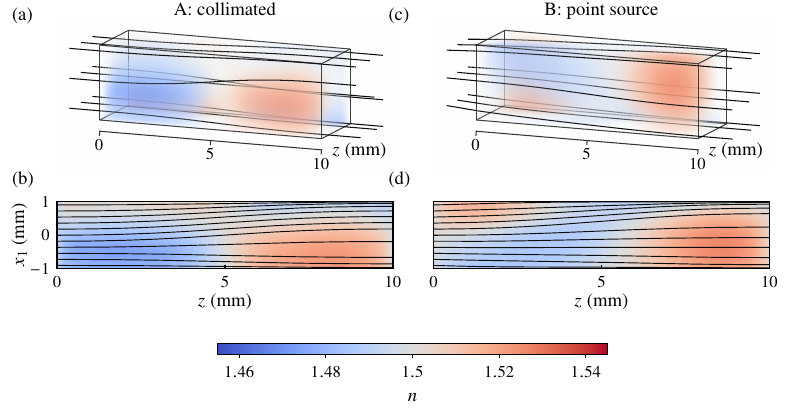}
 \caption{Index fields of Examples A and B. (a,c) Volume renderings with nine example rays. (b,d) Sections at $x_2=0$, where the rays launched in that plane are projected onto it.}
 \label{fig:fields}
\end{figure}

\FloatBarrier
The image errors are 0.032\% for Example~A and 0.090\% for Example~B (see Table~\ref{tab:examples}). Over the five initializations, they range from 0.032\% to 0.036\% and from 0.090\% to 0.108\%, respectively. The largest landing error among the sampled rays is 0.034 pixels for Example~A and 0.309 pixels for Example~B. As can be seen in Fig.~\ref{fig:single}, the residuals mostly follow edges in the images, particularly for the thin leaves of the plant in Example~B. In both index fields (see Fig.~\ref{fig:fields}), we can see that a broad region of low index in the first half of the lens bends the rays, whereas a region of high index in the second half straightens them.

\FloatBarrier
\section{GRIN slab for two target screens}
\label{sec:two}
\subsection{Compatible outgoing wavefront}
\begin{figure}[htbp]
 \centering
 \includegraphics{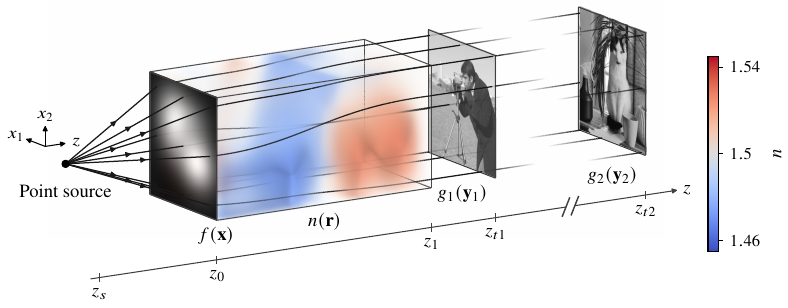}
 \caption{Design problem for two screens. The prescribed irradiances $g_1$ and $g_2$ are observed at two positions along the same beam. The distance between the screens is shortened in the drawing. Between the screens, the rays have small slopes that are not all equal, and connect different points of $g_1$ and $g_2$.}
 \label{fig:setup-two}
\end{figure}
We now wish to prescribe irradiances $g_1$ and $g_2$ on two screens at $z_{t1}$ and $z_{t2}>z_{t1}$, with target domains $\mathcal T_1$ and $\mathcal T_2$. This constrains the directions of the outgoing rays as well as their positions (see Fig.~\ref{fig:setup-two}), as the points $\mathbf y_1\in\mathcal T_1$ and $\mathbf y_2\in\mathcal T_2$ of a ray fix the straight segment in between. For homogeneous double-freeform lenses, such two-screen control has been achieved using iterative wavefront tailoring \cite{Feng2021}. Related inverse methods use two freeform reflectors for collimated input \cite{Braam2025}, or a reflector and a homogeneous lens for more general zero-\'{e}tendue sources \cite{Braam2026}. Just as the rays inside an isotropic lens form a normal congruence, the outgoing rays must be normal to a single wavefront. If we were to compute a separate mapping for each screen, the two target points of each ray would fix its direction, and this condition would generally be violated. We therefore compute the wavefront itself, as in \cite{Braam2025,Braam2026}, in the form of an optical path length $V_t$ on the second screen. The rays are now labeled by $\mathbf y_2$, and we define
\begin{equation}
 \begin{aligned}
 \mathbf p_t&=\nabla V_t(\mathbf y_2),\qquad
 p_{z,t}=\sqrt{\nexterior^2-|\mathbf p_t|^2}>0,\\
 \mathbf h_2(\mathbf y_2)&=\mathbf y_2-\Delta z\,
 \frac{\mathbf p_t}{p_{z,t}},\qquad
 \Delta z=z_{t2}-z_{t1}.
 \end{aligned}
 \label{eq:twomap}
\end{equation}
In these expressions, $\mathbf p_t$ and $p_{z,t}$ are the transverse and the axial momentum of the outgoing ray. Both remain constant along the straight ray, which crosses the first screen at $\mathbf y_1=\mathbf h_2(\mathbf y_2)$. Energy conservation between the screens requires
\begin{equation}
 g_2(\mathbf y_2)=g_1(\mathbf h_2(\mathbf y_2))
 \det\left(\frac{\partial\mathbf h_2}{\partial\mathbf y_2}\right),
 \label{eq:twomass}
\end{equation}
subject to the transport boundary condition $\mathbf h_2(\partial\mathcal T_2)=\partial\mathcal T_1$. Together, Eqs.~\eqref{eq:twomap} and~\eqref{eq:twomass} form a single equation for the unknown $V_t$. As $\mathbf p_t$ is the gradient of $V_t$, the outgoing rays of every solution will be normal to a wavefront.

Equation~\eqref{eq:twomass} has the same structure as Eq.~\eqref{eq:ot}. To show this, we write $V_t=-\nexterior\psi_2/\Delta z$, such that
$\mathbf p_t=-\nexterior\nabla\psi_2/\Delta z$. Equation~\eqref{eq:twomap} then gives
$\mathbf h_2=\mathbf y_2+\gamma\nabla\psi_2$, where $\gamma=(1-|\nabla\psi_2|^2/\Delta z^2)^{-1/2}$. The factor $\gamma$ is close to one if the slopes of the rays between the screens are small, and for $\gamma=1$, Eq.~\eqref{eq:twomass} reduces to Eq.~\eqref{eq:ot} with $f$ and $g$ replaced by $g_1$ and $g_2$. We solve Eq.~\eqref{eq:twomass} for $\psi_2$ with $\gamma$ retained, using a fixed-point iteration as in Section~\ref{sec:transport}, on successively finer grids.\ Afterwards, we check on a dense grid that $\mathbf h_2$ does not fold, i.e., that $\det(\partial\mathbf h_2/\partial\mathbf y_2)>0$. If it does fold, we smooth the spline coefficients of $V_t$ once using a Gaussian of half a grid spacing, and check again. If the mapping still folds, we reject it.

For a ray labeled by $\mathbf y_2$, the two mappings give the entrance point $\mathbf h_1(\mathbf y_1)$, where $\mathbf y_1=\mathbf h_2(\mathbf y_2)$ is its point on the first screen and $\mathbf h_1:\mathcal T_1\to\mathcal S$ is the inverse mapping of Section~\ref{sec:transport} for that screen, with potential $\psi_1$. By following the straight outgoing ray back from the second screen to the exit face, we obtain the exit point $\mathbf x_e=\mathbf y_2-(z_{t2}-z_1)\mathbf p_t/p_{z,t}$. Here, the transverse momentum is $\mathbf p_t$, and the optical path length is $V_t(\mathbf y_2)-\nexterior^2(z_{t2}-z_1)/p_{z,t}$ (up to a constant). These three quantities replace the conditions at the exit face that we used for collimated output in Section~\ref{sec:curves}.

The starting curves now consist of two parts. First, we distribute the displacement from the entrance point to $\mathbf y_1$ over the full depth using the profile $s(u)$, and evaluate $V_{\mathrm{lead}}$ with $\psi_1$ at $\mathbf y_1$. Second, the remaining displacement enters as $s_0(q)(\mathbf x_e-\mathbf y_1)$, where $q=\max(2u-1,0)$, together with a Hermite term in $q$ for the exit slope. As such, these two terms only act in the second half of the slab. We found that if they are distributed over the full depth instead, the curves of the example below cross. The network inputs are now given by $\mathbf y_1/a$, $(\mathbf x_e-\mathbf h_1)/a$, $\psi_1/a^2$, $V_t/a$, $\mathbf p_t/\nb$ and the first three powers of $2u-1$. Apart from these changes, the optimization procedure and the computation of the index are the same as for one screen.

\begin{figure}[tbp]
 \centering
 \includegraphics{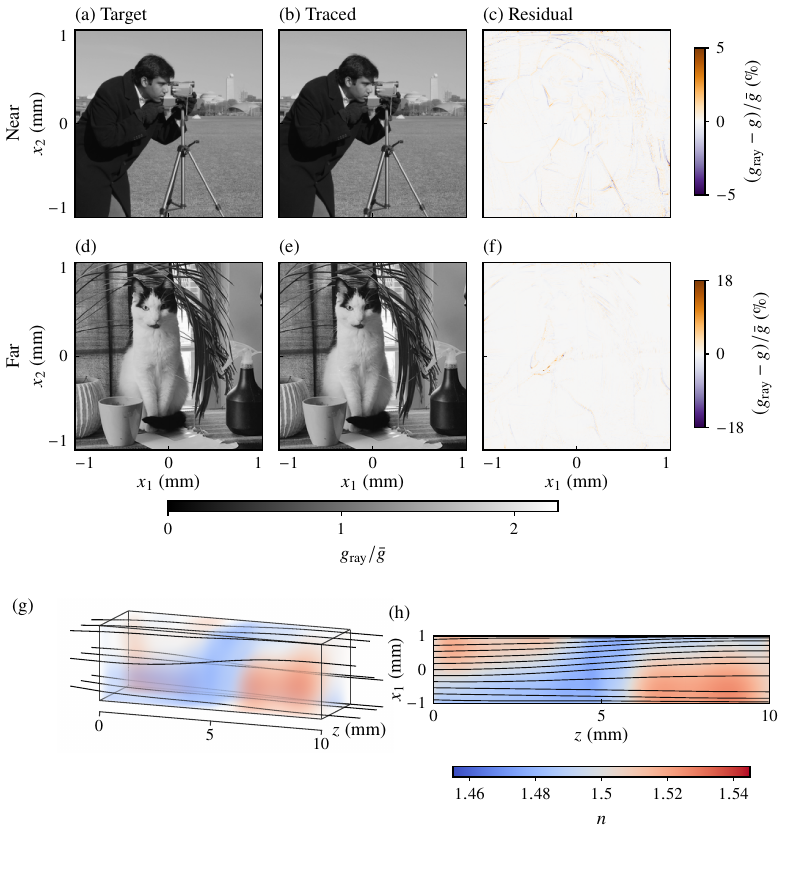}
 \caption{Two-screen results for \exampleref{point-two} on (a--c) the near screen and (d--f) the far screen. From left to right, the panels show the target, the traced image and the residual.\ In the color scales, $\bar g$ denotes the mean power per pixel. The largest residual magnitudes are 4.24\% (near) and 17.05\% (far).\ (g) Volume rendering with example rays, and (h) the section at $x_2=0$, drawn as in Fig.~\ref{fig:fields}.}
 \label{fig:two}
\end{figure}

\subsection{Two-screen example}
\exampleheading{point-two}{cameraman and cat on two screens}
A point source at $(0,0,-20)$\,mm illuminates a 10\,mm slab with the entrance irradiance of Example~A. The cameraman and cat images are now used as the targets at 10.5\,mm and 110.5\,mm. We used networks of width 40 (4371 fitted parameters), 4500 iterations and 16384 sample points, with all other settings left the same.

The design shown has image errors of 0.198\% on the near screen and 0.367\% on the far screen (see Fig.~\ref{fig:two} and Table~\ref{tab:examples}), while the five initializations give 0.173--0.217\% and 0.327--0.406\%. Before the fit, the two mappings have a transport error of 0.145\% on the far screen (which includes the error of the computed wavefront $V_t$) compared to 0.017\% on the near screen. The fit also adds more error on the far screen. This is because an error $\delta$ in the exit slope of a ray displaces it by a further $100\,\mathrm{mm}\times\delta$. As such, a slope error of $10^{-5}$ amounts to 1\,$\upmu$m. Over both screens and all initializations, the largest landing error among the sampled rays is 0.344 pixels. For the pixel-corner rays of Section~\ref{sec:evaluation}, which are far more numerous, the largest error is 1.32 pixels, which makes the ray-tube estimate less reliable there.

\FloatBarrier
\section{GRIN slab for an extended source}
\label{sec:extended}
\subsection{Phase-space source and index refinement}
\begin{figure}[htbp]
 \centering
 \includegraphics{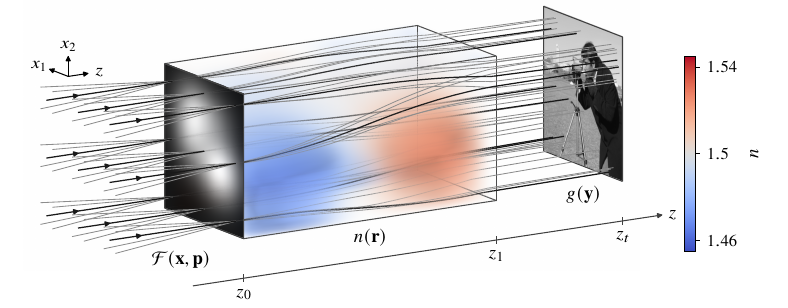}
 \caption{Extended-source variant of the design problem. At each entrance point, light is received from a range of directions, which is described by $\mathcal F(\mathbf x,\mathbf p)$. We want to determine some refractive index field $n(\mathbf{r})$ that will correctly transform this source into the irradiance $g$ on the target screen, whilst minimizing the angular spread of the outgoing beam.}
 \label{fig:setup-extended}
\end{figure}

So far, we have only considered sources with zero \'{e}tendue. However, real light sources always have non-zero \'{e}tendue, meaning they emit light from different points into different directions (see Fig.~\ref{fig:setup-extended}). Such an `extended' source is described by the distribution $\mathcal F(\mathbf{x},\mathbf{p})$ of power over the entrance position $\mathbf{x}$ and the incident transverse momentum $\mathbf{p}$, which satisfies
\begin{equation}
 \int \mathcal F\,\dd\mathbf{x}\,\dd\mathbf{p}=1,\qquad
 f(\mathbf{x})=\int \mathcal F(\mathbf{x},\mathbf{p})\,\dd\mathbf{p}.
 \label{eq:extended}
\end{equation}
\'{E}tendue is conserved in a lossless optical system \cite{Chaves2017}. If the beam leaves the lens through an area of the same size as the aperture, the range of directions in the outgoing beam is therefore at least comparable to that of the source. As such, the outgoing beam cannot be perfectly collimated, and reducing the angular spread of the beam must come at the cost of target irradiance accuracy. A number of methods have already been proposed for handling extended sources in non-GRIN freeform optics. For example, B\"osel and Gross \cite{Bosel2019} handle extended sources by imaging the pattern of a zero-\'{e}tendue design with a projection system, Wei et al.\ \cite{Wei2021} by deconvolving the blur that the source causes, and Heemels et al.\ \cite{Heemels2024} by differentiable ray tracing.

In the construction of Section~\ref{sec:single}, each point within the lens corresponds to a single ray. An extended source can therefore not be represented by this construction directly, though we can still use it as an initialization---particularly if the true source is still fairly close to a zero-\'{e}tendue one. We thus first design a lens for collimated input with the entrance irradiance $f$ of the extended source, and then refine the refractive index field of this lens by tracing rays of the extended source through it. To this end, we sample the index of the starting lens on a grid of $513\times513$ transverse and 129 axial nodes, and interpolate it using a cubic spline. We denote this initial solution as $n_{\mathrm{base}}$. Our refinement procedure then adds a correction that is expanded in cubic B-spline basis functions $B_k$, where the coefficients $\bm\xi=(\xi_k)$ are bounded by $|\xi_k|\leq0.03$. That is,
\begin{equation}
 n(\mathbf{r})=n_{\mathrm{base}}(\mathbf{r})
       +\sum_k\xi_k B_k(\mathbf{r}).
 \label{eq:refinement}
\end{equation}
We fit the coefficients on three successively finer grids. These have $41^2$, $321^2$ and $641^2$ basis functions in the transverse plane, and 17 along the axis in each case. The faces remain flat, though the correction does change the index at the faces, and hence also the refraction there.

In each evaluation of the lens, we trace a large sample of rays drawn from the extended source distribution $\mathcal F$, and collect their power on a grid of `detector' cells, which gives us an image $\mathbf g_{\mathrm{ray,det}}(\bm{\xi})$. In order for this image to be differentiable with respect to $\bm\xi$, we share the power of each ray among the four cells nearest its landing point using bilinear weights. The cells are one pixel wide on the two coarser grids. On the finest grid, they are half a pixel wide, and are summed in fours into pixels. The target $\mathbf g_{\mathrm{det}}$ is the prescribed density integrated against the same weights on the finest grid, and only needs to be computed once. An image formed on a screen may blur quickly behind it, depending on the spread of the outgoing beam. To mitigate this, the loss contains an optional penalty on the outgoing slopes, in addition to the image error $\mathcal D_\alpha$ and a penalty $P_{\mathrm{over}}$ on `escaped' rays, that is,
\begin{equation}
 \mathcal L_{\mathrm{ext}}=\mathcal D_\alpha+P_{\mathrm{over}}
 +\lambda\,\mathbb E\left[
 \left|\frac{\mathbf p_t}{p_{z,t}}\right|^2\right],
 \label{eq:extendedloss}
\end{equation}
where $\mathbb E$ denotes the average over source power, $\mathbf p_t$ and $p_{z,t}=\sqrt{\nexterior^2-|\mathbf p_t|^2}$ are the transverse and axial momentum of a ray behind the lens, and $\lambda$ is the weight of the slope penalty. The image error weights the residual by spatial frequency. Denoting the orthonormal discrete cosine coefficients of $\mathbf g_{\mathrm{ray,det}}-\mathbf g_{\mathrm{det}}$ and $\mathbf g_{\mathrm{det}}$ by $\widehat e_{kl}$ and $\widehat g_{kl}$, respectively, we define it as
\begin{equation}
 \mathcal D_\alpha=
 \frac{\sum_{k,l}\omega_{kl}|\widehat e_{kl}|^2}
      {\sum_{k,l}\omega_{kl}|\widehat g_{kl}|^2},\qquad
 \omega_{kl}=\alpha+\frac{1-\alpha}{1+k^2+l^2},
 \label{eq:imageloss}
\end{equation}
where the nonnegative integers $k,l$ index spatial frequencies. For $\alpha=1$, all weights are equal, and $\mathcal D_\alpha$ is simply the squared image error of Eq.~\eqref{eq:imageerror} on the detector cells. A smaller $\alpha$ gives more weight to coarse image structure, which helps guide the fit while the image is still blurred. We therefore raise $\alpha$ from 0.05 to 0.5 on the final grid. Rays missing the screen increase $\mathcal D_\alpha$ through the power they do not contribute. However, the gradient of $\mathcal D_\alpha$ vanishes for a ray that lands beyond the detector cells. To pull such rays back to the target domain, we define the penalty
\begin{equation}
 P_{\mathrm{over}}=\mathbb E\left[
 \frac{\operatorname{dist}(\mathbf y_{\mathrm{ray}}(\bm\xi),\mathcal T)}{a}\right],
 \label{eq:escape}
\end{equation}
where $\mathbf y_{\mathrm{ray}}(\bm\xi)$ is the point where a ray reaches the screen and $\operatorname{dist}$ denotes the Euclidean distance to the target domain.

We draw fresh source rays for every update. Their forward trajectories form the image, while a backward pass gives us the gradient of the loss with respect to the spline coefficients \cite{Teh2022}. As squaring a noisy residual would bias the image error upward, we instead multiply the residuals of two independent ray batches, whose sampling noise is uncorrelated. We reduce the noise in the updates further by using running averages of the residuals, as well as spatial smoothing of the coefficient gradients. We update the coefficients using Adam on the coarser grids, and SOAP \cite{Vyas2025} on the finest grid. The final lens is then given by the average of the late fine-grid iterates. We use freshly sampled rays to evaluate the lens. We report the output spread as the RMS slope $\sigma_{\mathrm{out}}=\sqrt{\mathbb E|\mathbf p_t/p_{z,t}|^2}$ of the outgoing rays. As their angles to the axis are small, this is nearly equal to the RMS of these angles, and we state it in mrad.

\begin{table}[tbp]
\caption{Zero-\'{e}tendue designs (top) and extended-source refinements
(bottom). Landing RMS and p99 are in pixels, using 8192 rays sampled
in proportion to source power. Extended-source errors account for
sampling noise; capture is the fraction of incident power reaching the
screen. Solve times, on an NVIDIA RTX~4090, include transport, fitting
and validity checks (also the zero-\'{e}tendue starting lens for the
extended source), excluding program compilation and the evaluation by
ray tracing.}
\label{tab:examples}
\centering\small
\setlength{\tabcolsep}{3pt}
\def\ExampleHeader{Design & $\varepsilon_I$ (\%) & $\varepsilon_{\rm OT}$ (\%)
& RMS / p99 (px) & Index range & Solve (s)\\}
\begin{tabular}{@{}lrrrrr@{}}
\toprule
\ExampleHeader
\midrule
\exampleref{collimated-cameraman} & 0.032 & 0.017 & 0.0014 / 0.0039 & 1.4698--1.5251 & 4.5\\
\exampleref{point-cat} & 0.090 & 0.016 & 0.0036 / 0.0103 & 1.4750--1.5272 & 4.5\\
\exampleref{point-two}, near & 0.198 & 0.017 & 0.0068 / 0.0211 & 1.4707--1.5309 & 18.8\\
\hspace{1em}far & 0.367 & 0.145 & 0.0085 / 0.0309 & & \\
\bottomrule\end{tabular}\par\medskip
\begin{tabular}{@{}lrrrrr@{}}
\toprule
Design & $\lambda$ & $\varepsilon_I$ (\%) & $\sigma_{\rm out}$ (mrad)
& Capture (\%) & Solve (s)\\
\midrule
\exampleref{extended-cameraman} & 0 & 2.94 & 50.5 & 99.51 & 42.4\\
 & 1 & 2.73 & 38.0 & 99.49 & 39.6\\
 & 10 & 3.87 & 29.1 & 98.98 & 40.0\\
\bottomrule\end{tabular}
\end{table}

\begin{figure}[tbp]
 \centering
 \includegraphics{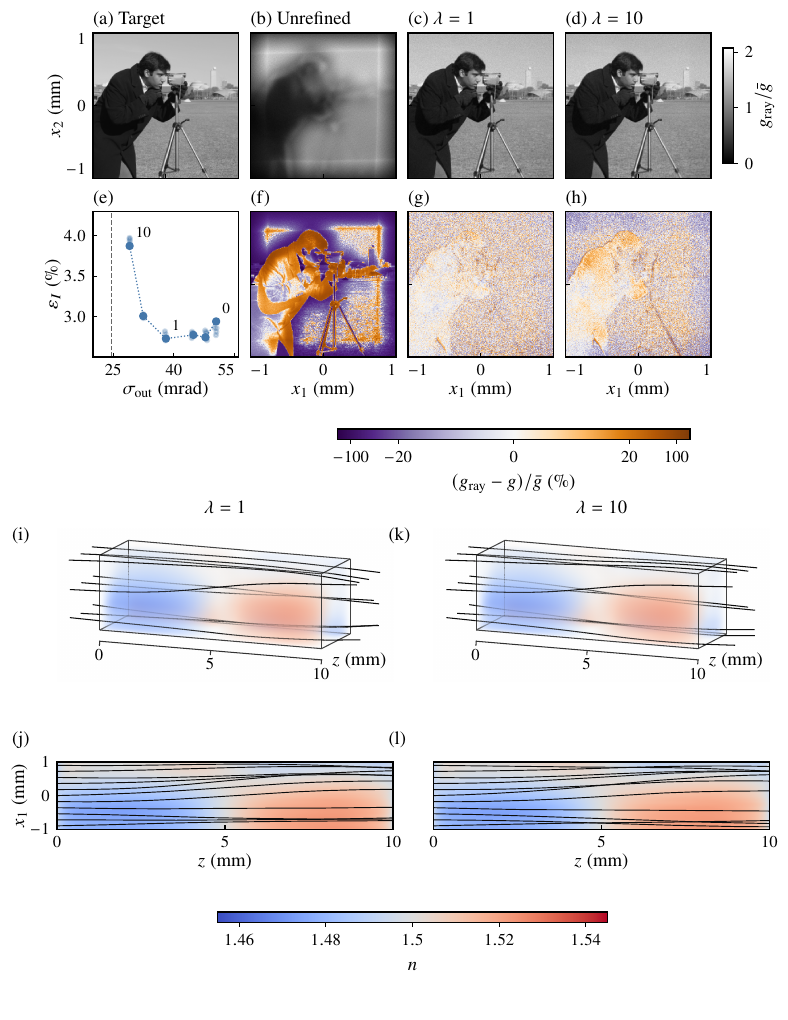}
 \caption{Extended-source results for \exampleref{extended-cameraman}. (a) Target. (b) Raw traced image before refinement, and (c,d) after refinement with $\lambda=1$ and $\lambda=10$. (e) Image error against RMS output slope for all six angular weights. Solid markers denote the illustrated initialization, faint markers the other four, and the dashed line the input spread. (f--h) Residuals of (b--d) on a common symmetric-logarithmic scale that is linear between $-5\%$ and $5\%$ and covers the full range. Each displayed image uses about 67 million rays (1024 per pixel on average). (i,k) Volume renderings of the refined index fields and (j,l) their sections at $x_2=0$, with the same sample of rays of the extended source in both fields.}
 \label{fig:extended}
\end{figure}

\subsection{Extended-source example}
\exampleheading{extended-cameraman}{extended input and cameraman target}
In this fourth example, we use the same geometry and the same entrance irradiance as in Example~A. The difference is that the incident directions are now distributed uniformly over a square of transverse momenta, i.e.,
\begin{equation}
 \mathcal F(\mathbf{x},\mathbf{p})=\begin{cases}
 f(\mathbf{x})/(4p_{\max}^2), & \mathbf{p}\in[-p_{\max},p_{\max}]^2,\\
 0, & \text{otherwise},
 \end{cases}\qquad p_{\max}=0.03.
 \label{eq:sourcefinite}
\end{equation}
This is still a narrow beam. The incident slopes are at most 0.03 ($1.7^\circ$) in the $x_1$-direction and in the $x_2$-direction, and the RMS value of the slopes is 24.5\,mrad. We compare six values of the angular weight, namely $\lambda=0$, 0.1, 0.3, 1, 3 and 10. All optimizations start from the same lens and use the same source. The image errors are measured on the target pixels. As before, they are computed from products of independent batches, for which we used four batches of $2^{22}$ rays. The images that are displayed, on the other hand, show the raw ray counts. That is, they are simple histograms, and thus also contain some sampling noise of the rays.

We first consider the lens before refinement. This is the spline $n_{\mathrm{base}}$ of the design for collimated input. For the extended source, this lens has an image error of 34.23\%, and only 86.38\% of the power reaches the target. In Fig.~\ref{fig:extended}(b), it can be seen that the pattern is blurred, and that some of the rays miss the target. The refinement improves this considerably. For $\lambda\le1$, the image error is reduced to 2.73--2.94\% (for the initialization that is shown). Furthermore, more than 99\% of the power reaches the target for $\lambda\le3$. However, if no angular penalty is used, the refinement makes the outgoing beam wider, and the output spread increases from 30.8\,mrad to 50.5\,mrad. With $\lambda=1$, the spread is 38.0\,mrad. This is about a quarter less, while the image error is 2.73\% (2.70--2.82\% over the five initializations). With $\lambda=10$, the spread is 29.1\,mrad. This is just below the spread of the unrefined lens, but the image error increases to 3.87\%.

The results for $\lambda=0$, 1 and 10 are listed in Table~\ref{tab:examples}, and the results for all weights and initializations are shown in Fig.~\ref{fig:extended}(e). For $\lambda\le1$, the image errors of the five initializations lie between 2.70\% and 2.94\%. Moreover, the ranges obtained for neighboring weights overlap. Therefore, these weights cannot be ranked by their image error. In contrast, the output spread differs clearly between the weights. For each weight, the five initializations agree within 0.6\,mrad, whereas the spread decreases from 50\,mrad for $\lambda=0$ to 38\,mrad for $\lambda=1$. Two of the designs with $\lambda=10$ were recomputed with twice the number of integration steps. In both cases, the image error changed by less than 0.002 percentage points, although finer integration is still needed for some individual rays. A complete solve, including the zero-\'{e}tendue starting design, takes roughly 40--43\,s.

\FloatBarrier
\section{Thickness, index constraints and freeform surfaces}
\label{sec:compact}
In the previous sections, we only considered slabs with a thickness of 10\,mm. In a thinner lens, however, the rays have to be shifted more in a shorter amount of space. This requires either a larger index contrast, refraction at curved faces, or both. In this section, we investigate how thin a lens for Example~A can be made if the index is restricted to some range. As an example, we assume the range $[1.401,1.557]$. The endpoints are the refractive indices of two transparent polymers that can be cast, namely PDMS \cite{Zhang2020} and the optical adhesive NOA61 (Norland Products). We do not claim that this is a manufacturable range; we merely use it to demonstrate the numerical effects of such a range. We compare three types of lenses: flat GRIN slabs (as before), homogeneous lenses with two freeform faces, and GRIN lenses with freeform faces. For the lenses with freeform faces, we also consider a limit on the `tilt' of the faces, which is defined as the angle between the normal of a face and the optical axis. As the faces are no longer flat, we measure the thickness by the total axial extent $T=\max_{\mathbf{x}}G(\mathbf{x})-\min_{\mathbf{x}}F(\mathbf{x})$, where the entrance and exit faces are given by the surfaces $z=F(\mathbf{x})$ and $z=G(\mathbf{x})$ over the aperture. For a slab, we have $T=L$, whereas for curved faces, $T$ is generally larger than the largest local thickness $t_{\max}=\max_{\mathbf x}[G(\mathbf x)-F(\mathbf x)]$.

\subsection{GRIN slabs}

\begin{figure}[tbp]
 \centering
 \includegraphics{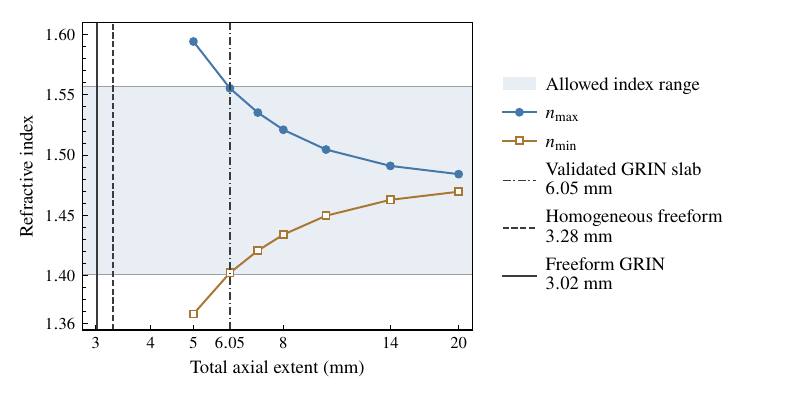}
 \caption{Largest and smallest index in the illuminated volume of GRIN slabs for Example~A, after centering, as a function of the total axial extent $T$ (note the logarithmic axis). The assumed range $[1.401,1.557]$ is shaded. The curves show the mean over three initializations (ten at 6.05\,mm). The range over the initializations is at most 0.0016 wide and is hidden by the curves. The vertical lines mark the designs without tilt limits.}
 \label{fig:thickness}
\end{figure}

For thick slabs, it follows from the leading-order term in Eq.~\eqref{eq:leading} that the relative contrast $n_{\max}/n_{\min}-1$ decreases approximately as $L^{-2}$. To find out what happens for thinner slabs, we repeated the optimization for a range of thicknesses (see Fig.~\ref{fig:thickness}). These fits used the same settings as for the 10\,mm slabs. After each fit, we centered the index range using the uniform factor of Section~\ref{sec:fit}, and checked whether it was contained in $[1.401,1.557]$. The results show that the thinner designs are still accurate, since the p99 error is below 0.016 pixels and the image error is below 0.103\%. As expected, however, the thinner designs require a wider index range.

The smallest thickness for which the index range was found to be sufficient for all ten random initializations is 6.05\,mm. All designs pass the checks of Section~\ref{sec:evaluation}. In particular, the index stays inside the range in the illuminated volume and its margin.

\subsection{Homogeneous double-freeform reference}
To put these results into perspective, we compare them with homogeneous lenses (lenses with a constant refractive index) with two freeform surfaces \cite{Rubinstein2007,Yadav2019}. We denote its index by $n_h$. For collimated input and output, all rays must have the same optical path length between the incident and outgoing plane wavefronts. Together with Snell's law, this condition determines the two surfaces from an optical mapping.

The lenses obtained in this way form a family with a single free parameter. This parameter is the distance between the two faces along an undeviated ray. As the mapping and the surfaces have to be recomputed for each value of this distance, we minimized the total axial extent $T$ over it numerically, using an initial coarse scan followed by a golden-section search. For the index of these homogeneous lenses, we used the upper end of the assumed range, $n_h=1.557$, as a higher index results in a thinner homogeneous lens. The thinnest lens we found has $T=3.284$\,mm. If the tilt of both faces is limited to $20^\circ$, the thinnest lens we found has $T=5.463$\,mm.

\subsection{Simultaneous surface and volume optimization}
\label{sec:curved}

\begin{figure}[htbp]
 \centering
 \includegraphics{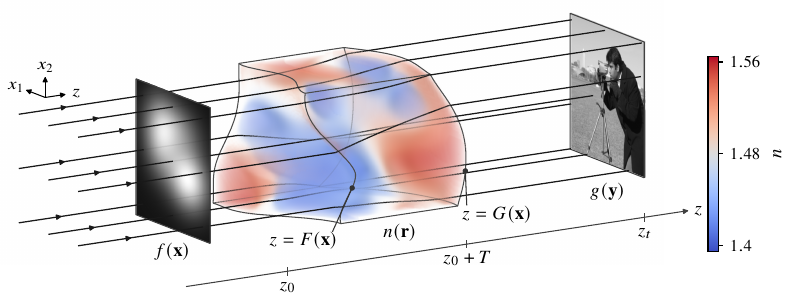}
 \caption{Freeform GRIN design problem. The faces $z=F(\mathbf x)$ and $z=G(\mathbf x)$ are designed together with the interior index $n(\mathbf r)$, under bounds on the total axial extent, the index range and (optionally) the face tilt.}
 \label{fig:setup-freeform}
\end{figure}
Finally, we consider GRIN lenses with freeform faces (see Fig.~\ref{fig:setup-freeform}). As a starting point, we use a homogeneous lens from the previous section, since this can be seen as a special case of a freeform GRIN lens. We use the lens for which the distance between the faces is 10\% larger than for the thinnest lens. Its faces are less steep, and in our tests the fits that started from this lens were more accurate than those that started from the thinnest lens itself. We also set $\nb=n_h=1.557$. During the optimization, the optical mapping is kept fixed, while we optimize the two neural networks, the constant optical path length between the two plane wavefronts, and a polynomial correction of degree six in $\mathbf x$ to each face.

A curved face requires some changes to the construction of Section~\ref{sec:curves}, since the normal of the face is no longer parallel to the axis. In particular, we use Snell's law at each face to match the tangential momentum to that of the exterior beam. After that, the face index determines the direction inside the lens. As before, each curve runs from its entrance point to the point $\mathbf y$, though these endpoints now lie on the curved faces. Along each curve, the coordinate $u$ still runs from 0 on the entrance face to 1 on the exit face, with $z$ increasing linearly in between instead of simply being equal to $z_0+Lu$ for all rays. We impose the resulting endpoint values and slopes, including $\partial_u\tilde V=\nabla_{\mathbf r}V\cdot\partial_u\mathbf r$, using cubic Hermite interpolation, which also reproduces the straight rays of the starting homogeneous lens. The normality loss of Eq.~\eqref{eq:normality} and the index are computed as before.
As surfaces of constant $u$ are no longer planes, we evaluate the determinant penalty and the crossing checks on planes of constant $z$.

To find the thinnest lens, we prescribed a sequence of upper bounds on $T$, and performed one fit for each. The loss is that of Eq.~\eqref{eq:idealloss}, with $\mathcal L_C$ from Eq.~\eqref{eq:envelope}, and the index-range penalty of Eq.~\eqref{eq:windowloss}. We added three quadratic penalties to this loss, each with a weight $\mu_G$, in order to enforce our geometric constraints. The first penalizes any excess of $T$ over the allowed bound, the second any point where the two faces cross ($G-F<0$), and the third any excess of $|\nabla F|^2$ or $|\nabla G|^2$ over the squared tangent of the tilt limit. The points where the fit finds the index extrema were also added to the sample points.

After each fit, we searched for any violations of the index range in the illuminated region, and of the extent and tilt bounds. Furthermore, we traced rays from a separate grid of entrance points. A design was accepted if the RMS landing error was below 0.1 pixels, and the maximum error was below one pixel. We report the smallest accepted extent.

\FloatBarrier
\subsection{Compactness results}
\begin{figure}[tbp]
 \centering
 \includegraphics{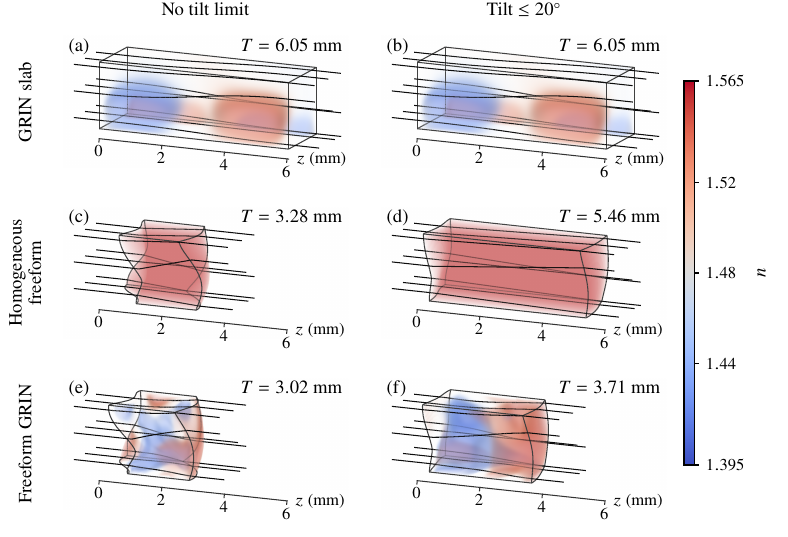}
 \caption{Compact lenses for Example~A, without a tilt limit (left) and with face tilts of at most $20^\circ$ (right). (a,b) The 6.05\,mm GRIN slab, shown in both columns. (c,d) Homogeneous double-freeform references with index 1.557. (e,f) Freeform GRIN lenses. The color scale extends beyond the assumed index range because the plots include the margin of Section~\ref{sec:evaluation}, where the range is not imposed on the freeform GRIN lenses.}
 \label{fig:compact}
\end{figure}
\begin{table}[tbp]
\caption{Compact lenses for Example~A. The assumed $[1.401,1.557]$
index range constrains the illuminated region.
$T$ is total axial extent and $t_{\max}$ the largest local thickness.
RMS and p99 use a common sample of 8192 rays drawn in proportion to
source power, with a screen 0.5\,mm behind each lens
(one pixel is 7.8125\,$\upmu$m).
The slab also satisfies the $20^\circ$ limit.}
\label{tab:compact}
\centering\small\setlength{\tabcolsep}{3pt}
\def\CompactHeader{Lens & $T$ (mm) & $t_{\max}$ (mm) & Tilt & Index range
& RMS ($\upmu$m) & p99 ($\upmu$m)\\}
\begin{tabular}{@{}lrrrrrr@{}}
\toprule
\CompactHeader
\midrule
GRIN slab & 6.050 & 6.050 & $0^\circ$ & 1.4030--1.5548 & 0.025 & 0.076\\
\addlinespace\multicolumn{7}{@{}l}{\textit{No tilt limit}}\\
Homogeneous & 3.284 & 2.288 & $50.2^\circ$ & 1.557 & 0.0110 & 0.0263\\
Freeform GRIN & 3.019 & 2.491 & $58.7^\circ$ & 1.4021--1.5559 & 0.228 & 0.639\\
\addlinespace\multicolumn{7}{@{}l}{\textit{Face tilts at most $20^\circ$}}\\
Homogeneous & 5.463 & 5.116 & $20.0^\circ$ & 1.557 & 0.0095 & 0.0300\\
Freeform GRIN & 3.707 & 3.343 & $19.9^\circ$ & 1.4023--1.5556 & 0.160 & 0.590\\
\bottomrule\end{tabular}
\end{table}

For the freeform GRIN fits, we used $\mu_R=10^3$, $\delta_n=0.0015$ and $\mu_G=10$, networks of width 40, 6500 iterations and 24576 sample points. The other constants of the loss are those of Section~\ref{sec:examples}. The rays of the acceptance test start from a $65\times65$ grid.

All designs have the same source, target, aperture and index range (see Fig.~\ref{fig:compact} and Table~\ref{tab:compact}). At 6.050\,mm, the GRIN slab is thicker than both homogeneous lenses. The freeform GRIN lenses, however, are shorter than the homogeneous lens with the same tilt constraint. In the case without the tilt limit, the difference is small: the freeform GRIN lens has $T=3.019$\,mm, which is 8.1\% less than the homogeneous reference. With face tilts limited to $20^\circ$, we find a larger difference. For this case, the freeform GRIN lens has $T=3.707$\,mm---32.1\% less than the homogeneous lens. In Fig.~\ref{fig:compact}, we can see that both freeform GRIN lenses have a high index near the faces and a lower index in the core. This is because a high index at a face allows it to produce a given transverse momentum with a smaller tilt.

It should be noted, however, that the homogeneous references are much more accurate than the compact GRIN lenses (see Table~\ref{tab:compact}). Nevertheless, all RMS errors are below 0.05 pixels on a screen 0.5\,mm behind the lens. On a screen that is farther away, these landing errors would be larger because of errors in the exit angles. All five initializations of each freeform GRIN design pass our validity checks, and the largest landing error among the sampled rays is below 0.52 pixels.

\section{Discussion and conclusion}
\label{sec:discussion}
We have presented an inverse method for the design of three-dimensional GRIN lenses, in which ray curves and an optical path length function are optimized simultaneously. In contrast to existing methods for GRIN beam shaping, it is not restricted to two dimensions or to paraxial beams, and the index can vary in all three directions. The 10\,mm slabs were designed in 4--19\,s, and the traced image errors are below 0.5\% on one or two screens. This demonstrates that the proposed method can be both fast and accurate, provided the optimal-transport solver used by the method is itself sufficiently accurate. The same holds if one lens has to produce different images on two screens. In that case, the error is largest on the far screen, though still below 0.41\%, as it also contains the error of the computed outgoing wavefront and is more sensitive to errors in the exit slopes of the rays.

We have also studied the effect of thickness on the required GRIN contrast. Within our assumed index range, the best flat GRIN slab for Example~A is thicker than the best homogeneous double-freeform lens we found. When we also allow the GRIN lens to have freeform surfaces, however, it is 8.1\% shorter than the homogeneous reference. If we additionally impose a limit on the tilt of freeform surfaces, then the GRIN lens is 32.1\% shorter. For this example, it therefore seems that bending the rays inside the material is most useful when the refraction at the surfaces is restricted. These are the best designs we found using our numerical methods, but we cannot guarantee that they are optimal. Moreover, the mapping was fixed in advance. For the slabs, we used the mapping for the quadratic cost, and for the freeform GRIN lenses that of the homogeneous lens.

The method itself also has a few limitations. In particular, normality is satisfied only approximately, and the invertibility of $\mathbf r(\boldsymbol\eta)$ is only checked at sampled points. Additionally, the ray-tube irradiances are just first-order estimates.

A more fundamental limitation is that the direct construction describes the light inside the lens by a single family of curves, such that each point within the lens corresponds to only a single ray. Because of this, it can only be used for sources with zero \'{e}tendue, such as a point source or a collimated beam, but not for more general extended sources. Still, we have shown that a zero-\'{e}tendue lens designed in such a way can be used as a starting point for this case. In our example with an RMS input spread of 24.5\,mrad, a refinement by differentiable ray tracing reduced the image error from 34\% to about 2.8\%. We additionally observed that the angular spread of the output increases when the image is corrected. This increase can be reduced by a penalty on the slopes of the outgoing rays, although a large penalty appears to lead to a less accurate image. We only tested a small input spread, and larger sources would have to be evaluated separately.

Beyond the limitations of the method itself, our model also has some limits. In particular, we assume geometrical optics. However, for a lens with the dimensions of our examples, diffraction cannot be neglected at the scale of a pixel. For a vacuum wavelength of $\lambda_0=0.55\,\upmu$m, the Fresnel length $\sqrt{\lambda_0 L/\nb}$ of a homogeneous slab \cite{BornWolf1999} is about 61\,$\upmu$m, whereas a pixel is 7.8\,$\upmu$m wide. For the 100\,mm of air between the two screens, the difference is even larger. That said, these examples mostly serve to evaluate the numerical performance of the method. More realistic distributions for illumination optics may therefore be less affected.

Furthermore, we did not consider the fabrication of these GRIN lenses. That is, which of these generated GRIN lenses can actually be fabricated depends on the process. Spatially varying index profiles have been printed in glass \cite{DyllaSpears2020}, written with three-dimensional control into polymer-filled porous scaffolds \cite{Ocier2020} and printed in photopolymers \cite{Tu2025}. However, the index ranges, gradients and feature sizes differ between these processes, and our assumed range only serves as a common basis for comparing designs here.

A few directions remain for future research. One would be to optimize the mapping as well, rather than leaving it fixed, which may result in thinner GRIN lenses. Another would be to investigate the use of our method as a starting point for further optimization. In particular, as with extended sources, the solution generated by this method may also serve as a useful starting point for a wave-optical refinement. Finally, dispersion, reflection losses and tolerances to the source and to manufacturing errors remain to be evaluated for a specific design and process. Overall, our results show that three-dimensional GRIN lenses for a prescribed irradiance can be designed directly from an optical mapping, without ray tracing during the optimization.

\FloatBarrier
\begin{backmatter}
\bmsection{Funding}
This work in the project MALIOD is funded by Holland High Tech---TKI HSTM via the PPS allowance scheme for public--private partnerships.
\bmsection{Acknowledgment}
We thank Remco Spelthan for providing the photograph of the cat used in Example~B. We used the generative AI tools Claude Code (Anthropic) and Codex (OpenAI) to assist with the implementation of the methods and of the plotting scripts.
\bmsection{Disclosures}
The authors declare no conflicts of interest.
\bmsection{Data availability}
Data underlying the results presented in this paper are not publicly available at this time but may be obtained from the authors upon reasonable request.
\end{backmatter}

\end{document}